\documentclass[letterpaper, 10 pt, conference]{ieeeconf}  

\IEEEoverridecommandlockouts                              
\usepackage{graphicx} \usepackage{amsmath}
\usepackage{amssymb}
\usepackage{subcaption}
\usepackage{cite}
\usepackage{xcolor}

\newtheorem{proposition}{Proposition}
\newtheorem{remark}{Remark}

\newtheorem{assumption}{Assumption}
\newtheorem{theorem}{Theorem}

\newcommand{\norm}[1]{\left\| #1 \right\|}

\newif\ifreview
\reviewfalse
\ifreview
  \newcommand{\GC}[1]{{\color{red} #1}}
  \newcommand{\GCM}[1]{{\color{blue} #1}}
  \newcommand{\GN}[1]{{\color{orange} #1}}
  \newcommand{\MdB}[1]{{\color{magenta}#1}}
\else
  \newcommand{\GC}[1]{#1}
  \newcommand{\GCM}[1]{#1}
  \newcommand{\GN}[1]{#1}
  \newcommand{\MdB}[1]{#1}
\fi

\newcommand{\R}{\mathbb{R}}

\newcommand{\T}{^\top}

\newcommand{\ellr}{\bar{\ell}}

\def\macropt/{{\texttt{MACROPT}}}

\usepackage{generic}
\usepackage{amsfonts}
\usepackage{algorithm,algorithmic}
\usepackage{hyperref}
\hypersetup{hidelinks}
\usepackage{textcomp}

\begin{document}
\title{\LARGE \bf Mean-field feedback optimization for leader-follower swarms}
\author{Gian Carlo Maffettone, Guido Carnevale, Giuseppe Notarstefano and Mario di Bernardo
\thanks{Corresponding authors: Giuseppe Notarstefano and Mario di Bernardo.}
\thanks{Gian Carlo Maffettone and Mario di Bernardo are with the Modeling and Engineering Risk and Complexity program, Scuola Superiore Meridionale, Naples, Italy (e-mails: {\footnotesize\tt name.surname@unina.it}).}
\thanks{Mario di Bernardo is also with the Department of Electrical Engineering and Information Technology, University of Naples Federico II, Naples, Italy.}
\thanks{Guido Carnevale and Giuseppe Notarstefano are with the Department of Electrical,  Electronic and Information Engineering,  Alma Mater Studiorum - Universit\`a di Bologna,  Bologna, Italy (e-mails: {\footnotesize\tt name.surname@unibo.it})}}

\maketitle
\pagestyle{empty}
\thispagestyle{empty}

\begin{abstract}
    We propose a mean-field feedback optimization approach to leader–follower scenarios in large-scale stochastic multi-agent systems. As customary in feedback optimization, our approach integrates control and optimization tasks within a single closed-loop system. To address the large-scale and stochastic nature of the system, we adopt a density-based approach via continuification and model the dynamics via Fokker-Planck equations. We thus formulate an infinite-dimensional optimization problem encoding the leader–follower objective and implement an approximate gradient flow driven by direct measurements of the evolving follower density. Using timescale separation analysis, we characterize the convergence and stability properties of the resulting closed-loop system. Numerical simulations illustrate our theoretical findings.
\end{abstract}

\section{Introduction}

Feedback optimization is a methodology \MdB{that aims at} simultaneously controlling a plant while optimizing some steady-state performance criterion~\cite{hauswirth2021optimization}. 
The approach finds applications in power systems~\cite{dall2016optimal,colot2024optimal}, multi-robot coordination~\cite{pichierri2024multi}, and pandemic control~\cite{bianchin2022novel}.

Mean-field feedback optimization \cite{FBO} extends this autonomous optimization framework to stochastic large-scale multi-agent settings. This methodology brings together \GN{multi-scale distributed optimization} \cite{brumali2025distributed} and density control strategies, which design control actions directly in the space of distributions \cite{maffettone2022continuification, chen2023density}. 

In many multi-agent applications, control can be exerted only through a subset of the agents. For instance, in traffic control with autonomous vehicles \cite{siri2021freeway, delle2019autonomous}, a small number of controlled cars is used to dampen stop-and-go waves in the surrounding traffic. Similarly, in robot-assisted crowd evacuation \cite{pan2026mixed, boukas2014robot}, few agents need to control the movements and safety of a large population.
We refer to such scenarios as leader-follower settings, which have recently been studied in the context of mean-field density control \cite{maffettone2025leader}.

In this work, we \GN{propose mean-field feedback optimization for large-scale leader-follower systems}. Specifically, we consider a population of controllable leaders that indirectly influences a population of uncontrolled followers. In line with the feedback optimization paradigm, the leaders must influence the followers so that a steady-state cost is optimized. This setting naturally captures shepherding problems \cite{lama2024shepherding}, where the cost measures how far the followers are from being gathered within a prescribed goal region, and it extends to more general density regulation tasks.

This work makes three contributions. First, we formulate the leader–follower problem as an infinite-dimensional optimization problem over the leaders’ density, constrained by the steady-state map that relates the leaders’ density to the followers’ density. Second, we design a feedback optimization controller in which the leaders’ density evolves along an approximate, mass-preserving gradient flow driven by measurements of the followers’ density, \GC{and we prove that the closed loop achieves asymptotic stationarity of the reduced objective and asymptotic tracking of the follower steady-state map} using a timescale-separation argument. Third, we apply the framework to shepherding and validate it numerically, both on the macroscopic model and in agent-based simulations.

The rest of the paper is organized as follows. In Section~\ref{sec:problem_statement}, we present the considered setup and state our problem. In Section~\ref{sec:control_design}, we outline our feedback optimization approach and state the closed-loop system theoretical properties. In Section~\ref{sec:sheperding}, we apply our framework for shepherding problems. Section~\ref{sec:conclusions} concludes the work.

\section{Mathematical setup and problem statement}
\label{sec:problem_statement}

We consider a leader-follower setting, in which control authority is delegated only to a subset of \GN{leader agents aiming at inducing a desired spatial behavior in the remaining follower agents of the population}. In the following, we describe the overall population dynamics from a microscopic point of view.

\subsection{Microscopic agents' dynamics}

We consider the following microscopic agents' dynamics:
\begin{subequations}\label{eq:agent_based_lf}
    \begin{align}
        \mathrm{d}x_i^L(t) &= u_i(t)\mathrm{d}t + \sqrt{2D^L}\mathrm{d}W_i^L(t), \quad i=1, \dots, N^L,\\
        \mathrm{d}x_i^F(t) &= \left(\alpha\sum_{j=1}^{N^L} g(x_i^F(t), x_j^L(t))\right)\mathrm{d}t + \sqrt{2D^F}\mathrm{d}W_i^F(t), \nonumber\\ &\quad\quad\quad\quad\quad\quad\quad\quad\quad\quad\quad\quad i=1, \dots, N^F,
    \end{align}
\end{subequations}
where $x_i^L,x_i^F\in \Omega \subset\mathbb{R}^d$ ($d \in\mathbb{N}_{>0}$) are the positions of the $i$-th leader or follower (note that we consider $N^L$ and $N^F$ leaders and followers, respectively) in the domain $\Omega$, $u_i$ is the control input applied to leader $i$, and $D^L, D^F>0$ are diffusion coefficients weighting the standard Wiener processes $W_i^L$ and $W_i^F$. The function $g$ models soft-core interactions between leaders and followers. The parameter $\alpha = 1/(N^L+N^F)$ is a normalization factor. We consider $\Omega$ to be equipped with boundary conditions such that agents cannot escape it (that is, periodic or no-flux).

\subsection{Macroscopic dynamics via continuification}

To obtain a tractable description of the population’s collective behavior, we perform \emph{continuification}. Specifically, we consider the mean-field limit $N^L, N^F \to \infty$ and recast the agent dynamics in~\eqref{eq:agent_based_lf} as
\begin{subequations}\label{eq:macro_lf}
    \begin{align}
        \rho^L_t(x, t) + \nabla\cdot\left[\rho^L(x, t)u(x, t)\right]  &= D^L\nabla^2\rho^L(x, t),\label{eq:lead_macro}
        \\
        \rho^F_t(x, t) + \nabla\cdot\left[\rho^F(x, t)v^{FL}(x, t)\right] &= D^F\nabla^2\rho^F(x, t),\label{eq:foll_macro}
    \end{align}
\end{subequations}
where $\rho^L$ and $\rho^F$ are the densities of leaders and followers, respectively, $u$ is the mean-field counterpart of $u_i$, while the mean-field leader-to-follower interactions are modeled by the velocity field $v^{FL}(x, t)$ defined as
\begin{align}
    v^{FL}(x, t) = \int_\Omega g(x-y)\rho^L(y, t)\,\mathrm{d}y =(g*\rho^L)(x, t).
\end{align} 
In line with the microscopic setting, we assume boundary conditions are such that mass is conserved (periodic boundary or no-flux at boundaries), that is $M^i = \int_\Omega \rho^i(x, t)\,\mathrm{d}x$ for $i = L, F$ is constant. Without any loss of generality, we consider
\begin{align}
    \int_\Omega \left[\rho^L(x, t) + \rho^F(x, t)\right]\,\mathrm{d}x = M^L + M^F = 1, \quad \forall t.
\end{align}
The typical assumption made in feedback optimization setups (see~\cite{hauswirth2021optimization,dall2016optimal,colot2024optimal,pichierri2024multi,bianchin2022novel}) that the plant admits an equilibrium parameterized by its input can be adapted quite naturally to our setting. In particular, we assume as follows that the follower dynamics admit an equilibrium density parameterized by the leader density.
\begin{assumption}[Existence of steady-states]\label{ass:steady_state_density}
    There exists a steady-state followers' density map $h: \mathcal{L}^2(\Omega)\to \mathcal{L}^2(\Omega)_+$ such that
    \begin{align}\label{eq:stazionarity}
        \nabla\cdot\left[h(\bar{\rho}^L)(x) v^{FL}(x,\bar{\rho}^L(x))\right] = D^F\nabla^2 h(\bar{\rho}^L)(x),
    \end{align}
    for all \GC{time-invariant leaders' densities $\bar{\rho}^L(x) \in \mathcal{L}^2(\Omega)$ and} $x \in \Omega$, with $\int_\Omega h(\bar{\rho}^L)(x)\,\mathrm{d}x = M^F$ and $h(\bar{\rho}^L)(x)>0\;\forall x\in\Omega$. Furthermore, for some $L_h>0$, it holds 
    \begin{align}
        \norm{h_{\bar{\rho}^L}(\bar{\rho}^L(x))} \leq L_h,\label{eq:lipschitz_h}
    \end{align} 
    for all $\bar{\rho}^L(x) \in \mathcal{L}^2(\Omega)$\footnote{$h(\rho^L)$ represents the followers' density, while  $h(\rho^L)(x)$ is its evaluation at $x\in\Omega$; moreover, $h_{\bar{\rho}^L}$ is to be interpreted as a Fréchet derivative and $\Vert \cdot \Vert$ as its norm}.
\end{assumption}

\GN{We remark that with a slight abuse of notation, $\bar{v}^{FL}(x, \bar{\rho}^L(x)) = (g*\bar{\rho}^L)(x)$, where we assume $\bar{\rho}^L$ is a stationary solution of the leaders' dynamics with $\bar{\rho}^L\ge0$ $\forall x\in\Omega$ and $\int_\Omega\bar{\rho}^L(x)\,\mathrm{d}x = M^L$.}

Having introduced the steady-state density map, we now impose a stability assumption on the corresponding stationary densities, analogous to the assumptions typically imposed on the plant equilibrium manifold in feedback optimization (see~\cite{hauswirth2021optimization,dall2016optimal,colot2024optimal,pichierri2024multi,bianchin2022novel}). To express this condition, we introduce an auxiliary system obtained by fixing \GN{a leaders' density} $\bar{\rho}^L(x) \in \mathcal{L}^2(\Omega)$ (with $\int_\Omega \bar{\rho}^L(x)\,\mathrm{d}x = M^L$ and $\bar{\rho}^L(x)\geq 0\;\forall x\in\Omega$) and rewriting the macroscopic follower dynamics~\eqref{eq:foll_macro} in terms of the error coordinate $\epsilon(x,t) := h(\bar{\rho}^L)(x) - \rho^F(x,t)$. With the leader density fixed at $\bar{\rho}^L$ (see Assumption~\ref{ass:steady_state_density}), the stationarity condition~\eqref{eq:stazionarity} yields the following error dynamics:
\begin{align}\label{eq:BL_system}
    \epsilon_t(x, t) + \nabla\cdot\left[\epsilon(x, t) v^{FL}(x,\bar{\rho}^L(x))\right] = D^F\nabla^2\epsilon(x, t).
\end{align}
Essentially, in this auxiliary system \GN{time variations of the leaders' density} $\rho^L(x,t)$ have been neglected under the idea of an ideal timescale separation between the evolution of $\rho^L(x,t)$ and $\rho^F(x,t)$.
In singular perturbation theory, system~\eqref{eq:BL_system} is typically referred to as \emph{boundary-layer system}.
System~\eqref{eq:BL_system} enjoys the following stability condition.
\begin{assumption}[Global exponential stability in $\mathcal{L}^2(\Omega)$]\label{ass:ges_steady_states}
    Given the functional $U(t) = \frac{1}{2}\| \epsilon(\cdot, t)\|_2^2$, where $\|\cdot\|_2$ is the $\mathcal{L}^2(\Omega)$-norm, system~\eqref{eq:BL_system} satisfies
    \begin{align}\label{eq:stability_condition}
       (U(t))_t \leq - K U(t),
    \end{align}
    where $K>0$ represents the rate of convergence. \GCM{Here, $K$ is independent of the admissible stationary leader density ($\bar\rho^L$)}.
\end{assumption}

Assumption~\ref{ass:ges_steady_states} guarantees the existence of a globally exponentially stable (in $\mathcal{L}^2(\Omega)$) steady-state manifold for the follower macroscopic dynamics \eqref{eq:foll_macro} in the idealized regime in which the leaders' density $\rho^L(x,t)$ does not change over time.

\subsection{Problem statement}

We are interested in bringing the followers distribution towards a steady-state \GN{by optimizing} some objective function as formalized in the constrained optimization problem
\begin{subequations}\label{eq:reduced_problem_distribution}
    \begin{align}
        \min_{\rho^F, \rho^L} &\int_\Omega \ell\left(\rho^F(x)\right)\,\mathrm{d}x
        \\
        &\mathrm{s.t.} \quad \rho^F(x) = h(\rho^L)(x),
        \label{eq:constraint}
    \end{align}
\end{subequations}
where $\ell$ is some spatial and distribution dependent cost. Problem~\eqref{eq:reduced_problem_distribution} characterizes the followers’ density only at steady state, as encoded by constraint~\eqref{eq:constraint} through the steady-state density map $h$ (see Assumption~\ref{ass:steady_state_density}). Plugging this constraint into the cost yields the so-called reduced optimization problem, that is the following:
\begin{align}\label{eq:uncostrained_problem}
    \min_{\rho^L} &\int_\Omega \ell\left(h(\rho^L)(x)\right)\,\mathrm{d}x.
\end{align}
\GN{For clarity of notation}, we use
\begin{align}\label{eq:l_bar}
    \bar{\ell}(\rho^L) := \ell(h(\rho^L)).
\end{align}
\begin{assumption}\label{ass:cost}
    The cost functional $\ellr$ is radially unbounded     and $\ell_h$ is $L_\ell$-Lipschitz     for some $L_\ell > 0$. We further consider the cost $\ellr$ is also bounded from below.
\end{assumption}

\section{Gradient-based Controller Design}
\label{sec:control_design}

To streamline notation, let us rewrite the leaders' mean-field dynamics as
\begin{align}\label{eq:leaders_contracted}
    \rho^L_t(x, t) = \Phi(x, t),
\end{align}
where
\begin{align}\label{eq:phi}
    \Phi(x, t) = \nabla\cdot\left[D^L\nabla\rho^L(x, t)-\rho^L(x, t)u(x, t)\right].
\end{align}
In what follows, we will treat $\Phi$ as \GN{a virtual leaders' control action; then, we will recover the drift $u$ from the desired $\Phi$.}

\subsection{Macroscopic control design}
The optimization problem \eqref{eq:uncostrained_problem} can be addressed via gradient flow. To follow this approach, we need a leaders' drift $u(x,t)$ such that
\begin{align}
    \Phi(x, t) 
    &= - \gamma [(\ell_h (h(\rho^L)h_{\rho^L}(\rho^L))(x,t)]\T + {B(t)},\label{eq:controller_static}
\end{align}
where, using the chain rule, we computed the gradient of \eqref{eq:l_bar} with respect to $\rho^L$ and introduced $B(t)$ defined as
\begin{align}
    {B(t) = \gamma \langle  [(\ell_h (h(\rho^L))h_{\rho^L}(\rho^L))(x,t)]\T \rangle_{\Omega}},
\end{align}
where $\langle\cdot\rangle_{\Omega}$ is the mean operator\footnote{For some function $f:\Omega \to\mathbb{R}$, $\langle f\rangle_\Omega = \frac{1}{\vert \Omega \vert} \int_\Omega f\,\mathrm{d}x$.}. Note that $B(t)$ is a time function that we use to enforce the integral mass constraint $\int_\Omega\rho^L(x,t)\,\mathrm{d}x = M^L$ $\forall t\geq 0$; \GCM{its dependence on space disappears due to the spatial integration of the mean operator}. We remark that despite the presence of such $B(t)$, $\Phi$ is still a gradient flow solution\footnote{The time derivative of the cost is $\left(\int_\Omega\ellr(\rho^L) \,\mathrm{d}x    \right)_t = -\gamma \int_\Omega (\bar{\ell}_{\rho^L}(\rho^L))^2 \,\mathrm{d}x + \gamma/\vert  \Omega\vert \left(\int_\Omega \bar{\ell}_{\rho^L}(\rho^L) \,\mathrm{d}x\right)^2 \leq 0$ for the Cauchy-Schwarz inequality.}. \GCM{The derivative $h_{\rho^L}(\rho^L)$ is understood in the Fréchet sense and is a bounded linear operator on $\mathcal{L}^2(\Omega)$. We write $h_{\rho^L}(\rho^L)v$ for its action on the entire field $v$, and use the shorthand $q\,h_{\rho^L}(\rho^L) = (h_{\rho^L}(\rho^L)^\dagger[q])\T$ where $\dagger$ denotes the $\mathcal{L}^2$ adjoint. Spatial evaluation takes place after these operations; $(\cdot)^\top$ remains the ordinary transpose.}

As we may not know the steady state density $h(\rho^L)(x, t)$ associated to the current $\rho^L(x,t)$, the controller~\eqref{eq:controller_static} cannot be implemented. In the vein of feedback optimization, we instead choose
\begin{align}\label{eq:lf_u}
    \Phi(x, t) = -\gamma[(\ell_h (\rho^F)h_{\rho^L}(\rho^L))(x, t)]\T + B(t),
\end{align}
with 
\begin{align}
    B(t) = \gamma\langle [(\ell_h (\rho^F)h_{\rho^L}(\rho^L))(x, t)]\T\rangle_{\Omega}.
\end{align}
Essentially, the unavailable steady-state follower density $h(\rho^L)$ has been replaced with the current follower density $\rho^F(x,t)$. This substitution is motivated by Assumption~\ref{ass:ges_steady_states}, which guarantees convergence of the follower density to the corresponding steady state when the leader density is held fixed.
Hence, by collecting~\eqref{eq:lf_u} with~\eqref{eq:foll_macro}, the resulting closed-loop system is
\begin{subequations}\label{eq:interconnected}
    \begin{align}
      &\rho^L_t(x, t) = -\gamma[(\ell_h (\rho^F)h_{\rho^L}(\rho^L))(x, t)]\T + B(t)
        \label{eq:interconnected_lead}
        \\
        &\rho^F_t(x, t) + \nabla\cdot\left[\rho^F(x, t)v^{FL}(x, t)\right] = D^F\nabla^2\rho^F(x, t).
        \label{eq:interconnected_foll}
    \end{align}
\end{subequations}
\GCM{In what follows, we consider that system \eqref{eq:interconnected} admits a global admissible solution, it is regular enough to justify chain rules and integrations and such that it makes $\| \bar{\ell}_{\rho^L}(\rho^L)(\cdot, t) - \langle \bar{\ell}_{\rho^L}(\rho^L)(\cdot, t)) \rangle_\Omega\|_2$ and $\Vert h(\rho^L) - \rho^F \Vert_2^2$ uniformly continuous.}
Then, the convergence properties of the closed-loop system~\eqref{eq:interconnected} are stated as follows.
\begin{theorem}\label{th:main}
    Let Assumptions~\ref{ass:steady_state_density}, \ref{ass:ges_steady_states}, and~\ref{ass:cost} hold and define 
    \begin{align}\label{eq:bar_gamma}
        \bar{\gamma} := \frac{K}{\frac{1}{2} L_h^2(1+L_\ell)^2 + 2L_h^2 L_\ell}.
    \end{align}
    Then, for all $\gamma \in (0,\bar{\gamma})$, the trajectories of system~\eqref{eq:interconnected} satisfy    \begin{subequations}
        \begin{align}
            &\lim_{t\to\infty} \| \bar{\ell}_{\rho^L}(\rho^L)(\cdot, t) - \langle \bar{\ell}_{\rho^L}(\rho^L)(\cdot, t)) \rangle_\Omega\|_2 = 0
            \\
            &\lim_{t\to\infty} \| h(\rho^L)(\cdot, t)-\rho^F(\cdot, t)\|_2 = 0,
        \end{align}
    \end{subequations}
    for all $(\rho^F(x,0), \rho^L(x,0)) \in \mathcal{L}^2(\Omega) \times \mathcal{L}^2(\Omega)$.
\end{theorem}
\begin{proof}
    Let us rewrite~\eqref{eq:interconnected} by using the error coordinate $\epsilon(x,t)$ used in~\eqref{eq:BL_system} and~\eqref{eq:lf_u}.
    In light of~\eqref{eq:stazionarity}, we get 
    \begin{subequations}\label{eq:interconnected_system_error}
        \begin{align}
            \rho^L_t(x, t)  = & -\gamma[(\ell_h (\rho^F)h_{\rho^L}(\rho^L))(x, t)]\T + B(t)
            \label{eq:ut_error}\\
            \epsilon_t(x, t) = &- \nabla\cdot\left[\epsilon(x, t) v^{FL}(x,\rho^L(x, t))\right] + D^F\nabla^2\epsilon(x, t) \nonumber\\&+ h_t(\rho^L)(x,t).
            \label{eq:interconnected_system_error_density}
        \end{align}
    \end{subequations}
    We note that, differently from the boundary-layer system~\eqref{eq:BL_system}, system~\eqref{eq:interconnected_system_error_density} contains also the drift term $h_t(\rho^L)(x,t)$ due to the fact that $\rho^L(x,t)$ is not time-invariant.
    Now, to assess the convergence properties of system~\eqref{eq:interconnected_system_error}, we consider the composite Lyapunov functional 
    \begin{align}
        V(t) := U(t) + W(t),
    \end{align}
    where
    \begin{align}
        U(t) &:= \frac{1}{2}\Vert \epsilon(\cdot, t)\Vert_2^2
        \\ 
        W(t) &:= \int_\Omega \ellr(\rho^L(x, t))\,\mathrm{d}x.
    \end{align}
    \GCM{Note that $U$ and $V$ are indeed functions of the leaders' and followers' densities. Our notation indicates the value of the function along the trajectory, that is $V(\rho^L(\cdot,t),\rho^F(\cdot,t))$ (the~$\cdot$ indicates that integral operations in the functional are taken with respect to space).}
    
    Let us separately handle the \GN{time derivative of $U$ and $W$ along the system trajectories}.
    \GN{Differentiating $U$}, we get
    \begin{align}
        (U(t))_t = \int_\Omega \epsilon(x, t)\epsilon_t(x, t)\,\mathrm{d}x.
    \end{align}
    By observing~\eqref{eq:interconnected_system_error_density}, we get
    \begin{align}
        (U(t))_t = &\int_\Omega \epsilon(x,t)\big(\nabla\cdot\left[-\epsilon(x, t) v^{FL}(x,\rho^L(x, t))\right]  \nonumber\\&+ \GC{D^F}\nabla^2\epsilon(x, t) \big)\,\mathrm{d}x  + \int_\Omega \epsilon(x,t)h_t(\rho^L)(x, t)\,\mathrm{d}x.\label{eq:U_t}
    \end{align}
    By observing the boundary-layer system~\eqref{eq:BL_system} and the stability condition~\eqref{eq:stability_condition} in Assumption~\ref{ass:ges_steady_states}, 
    we can bound the first term in the right-hand side of~\eqref{eq:U_t} and write
    \begin{align}
        \left(U(t)\right)_t \leq -K U(t) + \int_\Omega \epsilon(x, t)\, (h_{\rho^L}(\rho^L) \rho^L_t)(x, t)\,\mathrm{d}x,
    \end{align}
    where we also computed $h_t = h_{\rho^L}\rho^L_t$ in the second term by using the chain rule. Recalling \eqref{eq:leaders_contracted}, substituting $\Phi$ from \eqref{eq:lf_u} and dropping explicit dependence on space $x$ and time $t$, we get
    \begin{align}
        (U)_t \leq -K U -\gamma \int_\Omega \epsilon\, h_{\rho^L}(\rho^L) (b-\langle b\rangle_\Omega)\,\mathrm{d}x.
    \end{align}
    where we fixed
    \begin{align}\label{eq:b}
        b = (\ell_h(\rho^F)h_{\rho^L}(\rho^L))\T.
    \end{align}
    Let us further define 
    \begin{align}\label{eq:a}
        a = (\ell_h(h(\rho^L))h_{\rho^L}(\rho^L))\T.
    \end{align}
    Then, adding and subtracting $\gamma\int_\Omega \epsilon h_{\rho^L}(\rho^L) (a-\langle a \rangle_\Omega) \,\mathrm{d}x$, we get
    \begin{align}
        (U)_t \leq &-K U -\gamma \int_\Omega \epsilon\, h_{\rho^L}(\rho^L)(a-\langle a \rangle_\Omega)\,\mathrm{d}x
        \nonumber\\&-\gamma \int_\Omega \epsilon\, h_{\rho^L}(\rho^L) \left[(b-a) - \langle b-a\rangle_\Omega\right]\,\mathrm{d}x
        \label{eq:U_t_bound}
    \end{align}
    Recalling $\Vert h_{\rho^L}\Vert \leq L_h$ (see \eqref{eq:lipschitz_h} in Assumption~\ref{ass:steady_state_density}), we establish
    \begin{align}
        &\left\vert\int_\Omega \epsilon h_{\rho^L}(a-\langle a\rangle_\Omega)\,\mathrm{d}x\right\vert \leq L_h \Vert \epsilon\Vert_2 \Vert (a-\langle a\rangle_\Omega)\Vert_2,\\
        &\left\vert\int_\Omega \epsilon h_{\rho^L}[(b-a)-(\langle b\rangle_\Omega-\langle a\rangle_\Omega)]\,\mathrm{d}x\right\vert \\&\quad\quad\quad\quad\quad\leq L_h \Vert \epsilon\Vert_2 \Vert (b-a)-(\langle b\rangle_\Omega- \langle a\rangle_\Omega)\Vert_2,
    \end{align}
    where we also applied H\"older's inequality. Hence, 
    \begin{multline}
        (U)_t \leq -K U  + \gamma L_h \Vert \epsilon\Vert_2 \Vert (a-\langle a \rangle_\Omega)\Vert_2 \\+ \gamma L_h \Vert \epsilon\Vert_2\Vert (b-a)-(\langle b \rangle_\Omega-\langle a \rangle_\Omega)\Vert_2
    \end{multline}
    Moreover, since subtracting the mean does not increase the $\mathcal{L}^2(\Omega)$-norm\footnote{Given some function $f$ over $\Omega$, it holds $\Vert f -\langle f\rangle_\Omega \Vert_2^2 = \Vert f\Vert_2^2 -2\vert \Omega \vert\langle f \rangle_\Omega^2+\vert \Omega\vert\langle f \rangle_\Omega^2 \leq \Vert f\Vert_2^2$; then taking the square root, it results $\Vert f -\langle f\rangle_\Omega \Vert_2\leq \Vert f \Vert_2$.}, we establish
    \begin{align}
        (U)_t \leq &-K U  + \gamma L_h \Vert \epsilon\Vert_2 \Vert a-\langle a \rangle_\Omega\Vert_2 \nonumber\\&+ \gamma L_h \Vert \epsilon\Vert_2\Vert b-a\Vert_2.
    \end{align}
    
    Then, \GN{differentiating $W$} yields
    \begin{align}
        (W)_t = \int_\Omega \ellr_{\rho^L} (\rho^L) \rho^L_t \,\mathrm{d}x,
    \end{align}
    where we applied the chain rule computing the time derivative inside the integral. Recalling $\rho^L_t = \Phi$ \eqref{eq:leaders_contracted} and substituting $\Phi$ from \eqref{eq:lf_u}, we get
    \begin{align}
        (W)_t = -\gamma\int_\Omega \ellr_{\rho^L} (b-\langle b\rangle_\Omega) \,\mathrm{d}x = -\gamma\int_\Omega a\, (b-\langle b\rangle_\Omega) \,\mathrm{d}x ,
    \end{align}
    The previous relation can be equivalently written as
    \begin{align}
        (W)_t =  -\gamma\int_\Omega (a-\langle a\rangle_\Omega)\, (b-\langle b\rangle_\Omega) \,\mathrm{d}x,
    \end{align}
    because $\int_\Omega \langle a \rangle_\Omega (b-\langle b \rangle_\Omega)\,\mathrm{d}x = \langle a \rangle_\Omega\int_\Omega (b-\langle b \rangle_\Omega)\,\mathrm{d}x = 0$ by construction. 
    
    Adding and subtracting $(a-\langle a\rangle_\Omega)$ in the second factor in the integrand, we get
    \begin{align}
        (W)_t = &-\gamma\int_\Omega (a-\langle a\rangle_\Omega)^2 \,\mathrm{d}x \\&- \gamma \int_\Omega (a-\langle a\rangle_\Omega) \left[(b-a) - \langle b-a \rangle_\Omega\right] \,\mathrm{d}x.
        \label{eq:W_t_bound}
    \end{align}
    Similarly to what was done for $U_t$, we further establish
    \begin{align}
        (W)_t \leq -\gamma \Vert a - \langle a\rangle_\Omega\Vert_2^2 + \gamma \Vert a-\langle a \rangle_\Omega\Vert_2 \Vert (b-a)\Vert_2.
    \end{align}

    We recall that, given the definition of $a$ and $b$ in \eqref{eq:a} and \eqref{eq:b}, it holds
    \begin{multline}
        \Vert b-a\Vert_2  = \Vert((\ell_h(\rho^F)-\ell_h(h(\rho^L)))h_{\rho^L}(\rho^L))^\top\Vert_2 \\ \leq L_h \Vert((\ell_h(\rho^F)-\ell_h(h(\rho^L)))\Vert_2 \\\leq L_h L_\ell \Vert\rho^F-h(\rho^L)\Vert_2 = L_h L_\ell \Vert\epsilon\Vert_2,
    \end{multline}
    where we used the operator bound~\eqref{eq:lipschitz_h} in \GC{Assumption~\ref{ass:steady_state_density}}, the equality of the operator norms of an operator and its adjoint, and Assumption~\ref{ass:cost}. This yields the following bound for $V_t$:
    \begin{multline}\label{eq:V_t_2}
        (V)_t \leq - K U + 2\gamma L_h^2L_\ell U + \gamma\sqrt{2} L_h \sqrt{U} \Vert a - \langle a\rangle_\Omega\Vert_2  \\-\gamma \Vert a - \langle a\rangle_\Omega\Vert_2^2 + \gamma \sqrt{2}L_h L_\ell \sqrt{U} \Vert a - \langle a\rangle_\Omega\Vert_2 
    \end{multline}
    
    Hence, we can reformulate the right-hand side of~\eqref{eq:V_t_2} as the quadratic form
    \begin{align}
        V_t \leq -\begin{bmatrix}
            \Vert a-\langle a\rangle_\Omega\Vert_2\\ \sqrt{U}
        \end{bmatrix}^\top Q(\gamma)
        \begin{bmatrix}
            \Vert a-\langle a\rangle_\Omega\Vert_2\\ \sqrt{U}
        \end{bmatrix},
    \end{align}
    where 
    \begin{align}
        Q(\gamma) = \begin{bmatrix}
            \gamma & -\frac{\gamma L_h(1+L_\ell)}{\sqrt{2}}
            \\
            -\frac{\gamma L_h(1+L_\ell)}{\sqrt{2}} & K-2\gamma L_h^2 L_\ell
        \end{bmatrix}.
    \end{align}
    Thus, to ensure stability, we need the matrix $Q(\gamma) = Q(\gamma)\T \in \R^{2\times 2}$ to be positive definite, that is
    \begin{align}
        \begin{cases}
        \gamma > 0
        \\
        \gamma K - 2\gamma^2  L_h^2 L_\ell -\frac{\gamma^2}{2} L_h^2(1+L_\ell)^2 >0,
        \end{cases}
    \end{align}
    which is equivalent to  $\gamma \in (0,\bar{\gamma})$ (see~\eqref{eq:bar_gamma}).
    With this choice of $\gamma$ and by denoting with $q > 0$ the smallest eigenvalue of $Q(\gamma)$, we can further bound~\eqref{eq:V_t_2} as 
    \begin{align}
        V_t \leq -q\left(\Vert a-\langle a \rangle_\Omega\Vert_2^2 + \frac{\norm{\epsilon}_2^2}{2}\right).
    \end{align}
    Hence, $V$ decreases along the system trajectories as long as $\Vert a-\langle a \rangle_\Omega\Vert_2^2$ and $\Vert \epsilon\Vert_2^2$ are not identically $0$. Hence, Barbalat's lemma concludes the proof.
\end{proof}
\begin{remark}
    Asymptotically in time, Theorem~\ref{th:main} implies $\|\ellr_{\rho^L}(\rho^L) - \langle \ellr_{\rho^L}(\rho^L)\rangle_\Omega\|_2 = 0$. This is analogous \GN{to saying} that $\ellr_{\rho^L}(\rho^L) -  \langle \ellr_{\rho^L}(\rho^L)\rangle_\Omega$ is $0$ a.e., \GN{thus making the steady state} of subsystem~\eqref{eq:interconnected_lead} a stationary point of problem~\eqref{eq:reduced_problem_distribution} \GN{(in which the mass conservation $\int_\Omega \Phi\,\mathrm{d}x = 0$ is enforced by the term $B(t)$)}.
\end{remark}

\GN{The developed control procedure outputs a desired $\Phi$}, see~\eqref{eq:leaders_contracted}. To determine the corresponding leaders' drift $u$, we exploit the relation given in \eqref{eq:phi}. However, this relation is not enough to uniquely determine the vector field $u$, pointing at the need for a closure to the problem. Hence, we impose a zero-curl condition
\begin{align}\label{eq:div_curl}
    \begin{cases}
        \nabla\cdot\left[J(x, t)\right]= \Phi(x, t)
        \\
        \nabla\times\left[J(x, t)\right] = 0,
    \end{cases}
\end{align}
where we posed $J = D^L\nabla\rho^L-\rho^Lu$. We introduce the potential $\varphi$ such that $J=-\nabla\varphi$, and recast \eqref{eq:div_curl} as the Poisson problem
\begin{align}
    \nabla^2\varphi(x, t)  = -\Phi(x, t),
\end{align}
to be equipped with boundary conditions in accordance with those of \eqref{eq:macro_lf}. We remark that the compatibility condition $\int_\Omega \Phi \,\mathrm{d}x = 0$ is fulfilled by construction\footnote{\GCM{The compatibility condition \(\int_\Omega\Phi\,dx=0\) ensures that the resulting Poisson problem admits a solution with periodic boundary conditions, or with homogeneous Neumann conditions \(\nabla\varphi\cdot\hat{n}=0\) in the no-flux case. This construction therefore selects an admissible flux without requiring \(\Omega\) to be simply connected.}}. This problem can be solved via Fourier series yielding $\varphi$ and consequently $J$. Finally, we recover $u$ from $J$ as 
\begin{align}\label{eq:u_finale}
    u(x,t) = \frac{D^L\nabla\rho^L(x, t) - J(x, t)}{\rho^L(x, t)}.
\end{align}
\begin{remark}
    The analysis in Theorem~\ref{th:main} treats $\rho^L$ as an element of $\mathcal{L}^2(\Omega)$ and does not enforce nonnegativity of the leaders' density along the gradient flow~\eqref{eq:interconnected_lead}. However, the reconstruction~\eqref{eq:u_finale} requires $\rho^L(x,t)>0$, and physically meaningful velocities require $u$ to be bounded. In the numerical implementation of Section~\ref{sec:sheperding}, we therefore bound the denominator of~\eqref{eq:u_finale} from below and saturate the resulting velocity field. These implementation safeguards are not covered by Theorem~\ref{th:main}; extending the analysis to positivity-preserving and input-constrained versions of the controller is left for future work \GC{(see, e.g.,~\cite{bianchin2021time} for a constrained setup in finite-dimensional feedback optimization).}
\end{remark}

\subsection{Macro-micro and Micro-macro bridges}
In real world problems, the macroscopic control action $u$ in \eqref{eq:u_finale} needs to be reconciled with the microscopic dynamics \eqref{eq:agent_based_lf}. Hence, we compute the leaders' inputs $u_i(t)$ via a spatial collocation method as in \cite{maffettone2022continuification} yielding
\begin{align}\label{eq:macro-micro-bridge}
    u_i(t) = u(x_i^L(t),t).
\end{align}

On the other hand, the computation of $u$ \GN{requires to know} the positions of follower agents. To this aim, we equip leaders with a kernel density estimation method, that is, to compute $u_i$, \GN{leader $i$ uses the estimation}
\begin{align}
    \hat{\rho}^{F,i}(x, t) = \frac{M^F}{N^F}\sum_{j=1}^{N^F} \mathcal{K}\left({x-x^j_F(t)}\right),
\end{align}
where $\mathcal{K}$ is a suitable kernel function, that is $\mathcal{K}(x)\geq 0\; \forall x\in\Omega$ and $\int_\Omega \mathcal{K}(x) \,\mathrm{d}x = 1$.

\section{Application to Shepherding}
\label{sec:sheperding}

In this section, we apply our feedback optimization framework to address shepherding problems.

\subsection{Theoretical setup}

We tackle a shepherding problem \cite{lama2024shepherding}, in which leaders are tasked with collecting followers into a predefined goal region through a repulsive action. \GCM{We consider leaders and followers obey the dynamics in \eqref{eq:agent_based_lf} with $g$ chosen as the periodic repulsive kernel 
\begin{align}\label{eq:int_kern}
    g(x) = \beta\frac{\mathrm{sgn}(x)}{\mathrm{e}^{2\pi/L}-1} \left[\mathrm{e}^{\frac{2\pi-\vert x\vert }{L}} - \mathrm{e}^{\frac{\vert x\vert}{L}}\right],
\end{align}
where $\beta$ modulates the amplitude of interaction and $L$ is the characteristic interaction length. In our mean-field setting, the agent-based dynamics in \eqref{eq:agent_based_lf} can be recast as the Fokker-Planck equations \eqref{eq:macro_lf}, for which we establish the following propositions.
As such instrumental results are general and hold for Fokker-Planck dynamics driven by time-invariant velocity fields, we give them for a generic density $\rho:\Omega\times\mathbb{R}_{\geq 0}$.
\begin{proposition}\label{th:ss_existence}
    Let us consider the Fokker-Planck dynamics 
    \begin{align}\label{eq:FP}
        \rho_t(x, t) + \nabla \cdot\left[\rho(x, t) \bar{v}(x)\right] = D \nabla^2\rho(x, t)
    \end{align}
    subject to a time invariant drift $\bar{v}$ and where $D>0$ is a diffusion coefficient. If boundary conditions allow for the conservation of the mass, that is $\int_\Omega\rho\,\mathrm{d}x := M$ $\forall t\geq0$ (periodic or no-flux boundary conditions), \eqref{eq:FP} admits the steady-state solution
    \begin{align}\label{eq:ss_density}
        h(\bar{v}(x)) = \bar{\rho}(x) = A\,\mathrm{exp} \left[\frac{\int \bar{v}(x)\,\mathrm{d}x}{D}\right],
    \end{align}
    where 
    \begin{align}\label{eq:A}
        A = \frac{M}{\int_{\Omega}\mathrm{exp}[\int \bar{v}(x)\,\mathrm{d}x/
        D]\,\mathrm{d}x}.
\end{align}
\end{proposition}
\begin{proof}
    To compute steady-state solutions of \eqref{eq:FP}, we fix $\rho_t =  0$, yielding
\begin{align}\label{eq:equilibrium_cond}
    \nabla\cdot\left[\bar{\rho}(x) \bar{v}(x) - D\nabla\bar{\rho}(x)\right] = 0.
\end{align}
The previous relation is fulfilled if
\begin{align}
    \frac{\nabla\bar{\rho}(x)}{\bar{\rho}(x)} = \frac{\bar{v}(x)}{D}.
\end{align}
This is analogous to 
\begin{align}
    \nabla\left[\log(\bar{\rho}(x))\right] = \frac{\bar{v}(x)}{D}.
\end{align}
The previous relation is fulfilled if
\begin{align}
    \log(\bar{\rho}(x)) = \frac{\int \bar{v}(x)\,\mathrm{d}x}{D} + B,
\end{align}
where $B$ is an arbitrary constant. Applying the exponential at both members, we recover the steady-state density profile in \eqref{eq:ss_density}, where $A$ is an arbitrary constant that can be finally set as in \eqref{eq:A} to ensure $\bar{\rho}$ integrates to $M$.
\end{proof}
\begin{remark}
    The antiderivative $\int\bar{v}(x)\,\mathrm{d}x$ in~\eqref{eq:ss_density} is well defined for $d=1$; for $d\geq 2$, Proposition~\ref{th:ss_existence} requires $\bar{v}$ to be a gradient field, $\bar{v}=\nabla\psi$, in which case $\int\bar{v}(x)\,\mathrm{d}x$ is to be read as $\psi$. Moreover, on a periodic domain the steady state~\eqref{eq:ss_density} must itself be periodic, which in $d=1$ requires $\int_\Omega \bar{v}(x)\,\mathrm{d}x=0$. Both conditions hold in the setting considered here: $\Omega$ is one-dimensional and, since the kernel $g$ in~\eqref{eq:int_kern} is odd and periodic, $\int_\Omega (g*\bar{\rho}^L)(x)\,\mathrm{d}x = \int_\Omega g(x)\,\mathrm{d}x\int_\Omega\bar{\rho}^L(y)\,\mathrm{d}y = 0$ for any leaders' density $\bar{\rho}^L$.
\end{remark}

Let us introduce $e := \bar{\rho} - \rho$, where $\rho$ obeys \eqref{eq:FP} and $\bar{\rho}$ is defined in \eqref{eq:ss_density}. Differentiating $\epsilon$ in time yields
\begin{align}\label{eq:err_dyn}
    e_t(x,t) + \nabla\cdot\left[e(x, t) \bar{v}(x)\right] = D\nabla^2e(x, t),
\end{align}
where we applied the steady-state condition  \eqref{eq:equilibrium_cond}. This error system is subject to boundary conditions coming from those of $\rho$. Specifically, the mass conservation of $\rho$ ensures $\int_\Omega e \,\mathrm{d}x = 0$ $\forall t\geq 0$.

\begin{proposition}\label{th:stability_time_invariant}
    If 
    \begin{align}
        DK_{PW} > \frac{\Vert \bar{v}(x)\Vert_\infty^2}{D} ,
    \end{align}
    where
    $K_{PW}>0$ is the Poincaré constant of $\Omega$, i.e., $\Vert\nabla f\Vert_2^2\geq K_{PW}\Vert f\Vert_2^2$ for all zero-mean $f\in H^1(\Omega)$, then $e$ globally, exponentially converges to 0 in $\mathcal{L}^2(\Omega)$.
\end{proposition}
\begin{figure*}[t]
    \centering
    \begin{subfigure}[t]{0.3\linewidth}
        \centering
        \includegraphics[width=\linewidth]{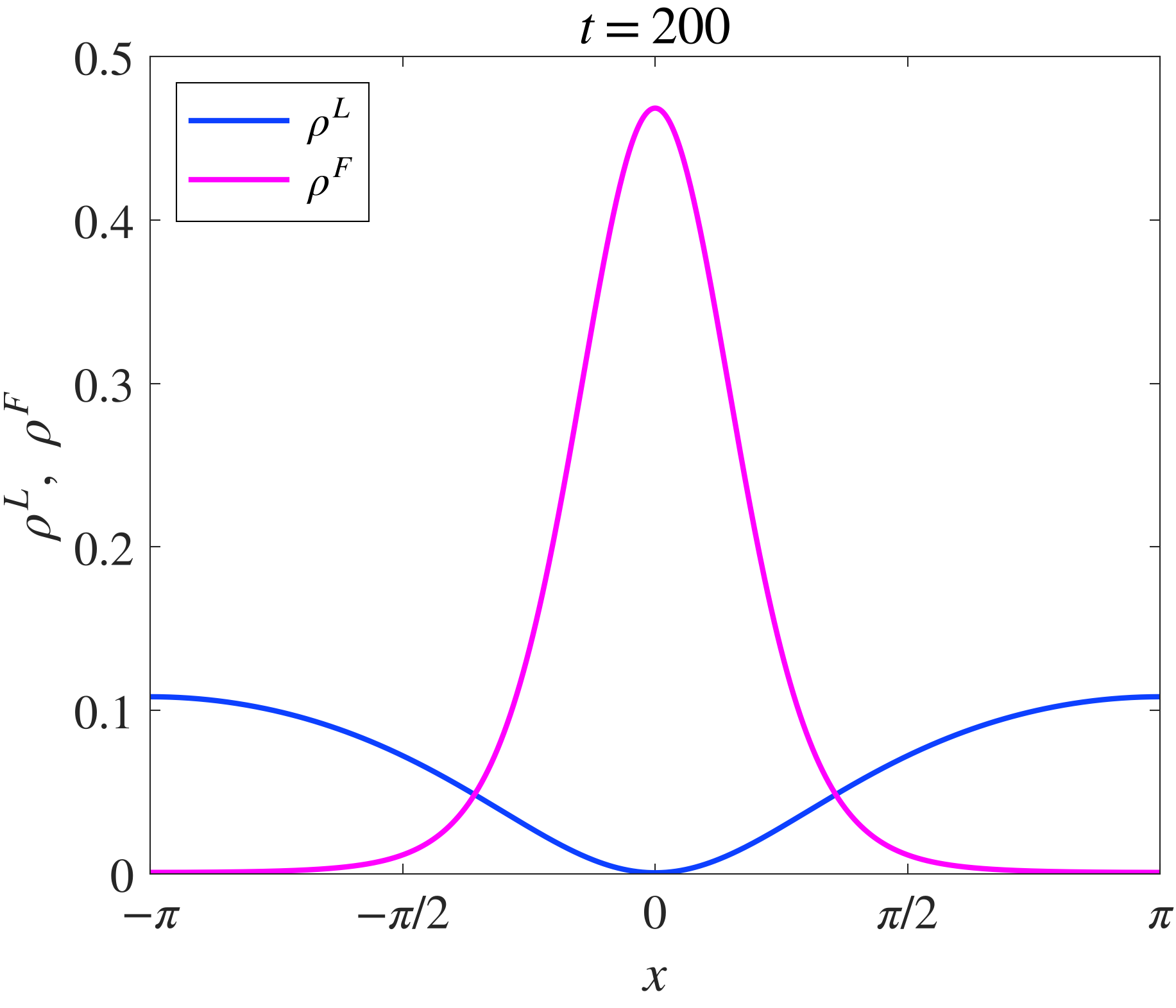}
        \caption{}
        \label{fig:displacement_lf_macro}
    \end{subfigure}
    \hfill
    \begin{subfigure}[t]{0.3\linewidth}
        \centering
        \includegraphics[width=\linewidth]{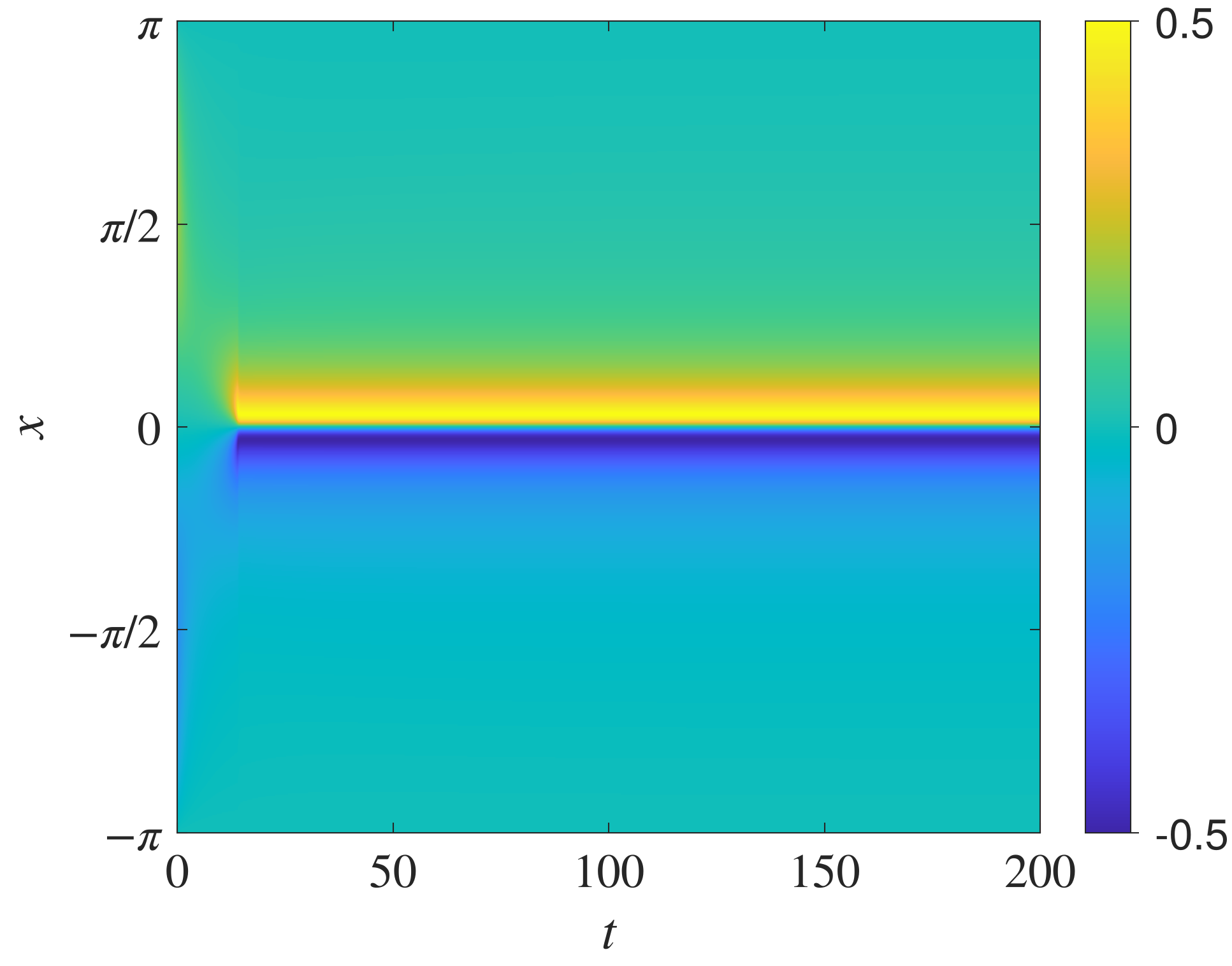}
        \caption{}
        \label{fig:u_lf_macro}
    \end{subfigure}
    \hfill
    \begin{subfigure}[t]{0.3\linewidth}
        \centering
        \includegraphics[width=\linewidth]{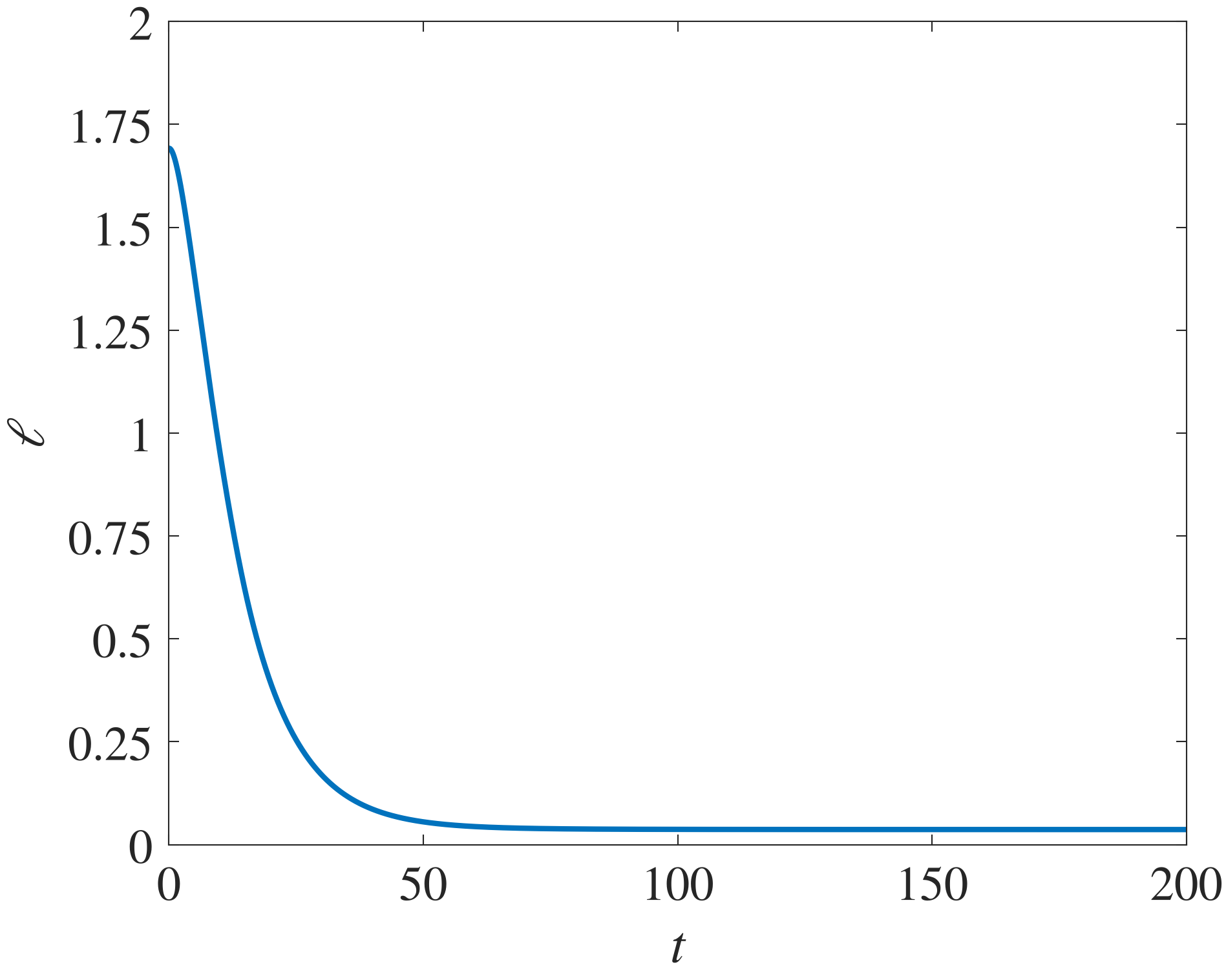}
        \caption{}
        \label{fig:cost_lf_macro}
    \end{subfigure}
    \caption{Shepherding macroscopic validation. (a) Leader and follower densities at the final time. (b) Leader control field in time and space. (c) Time evolution of the observed cost.}
    \label{fig:shepherding_macro}
\end{figure*}
\begin{figure}[t]
    \centering
    \begin{subfigure}[t]{0.49\linewidth}
        \centering
        \includegraphics[width=\linewidth]{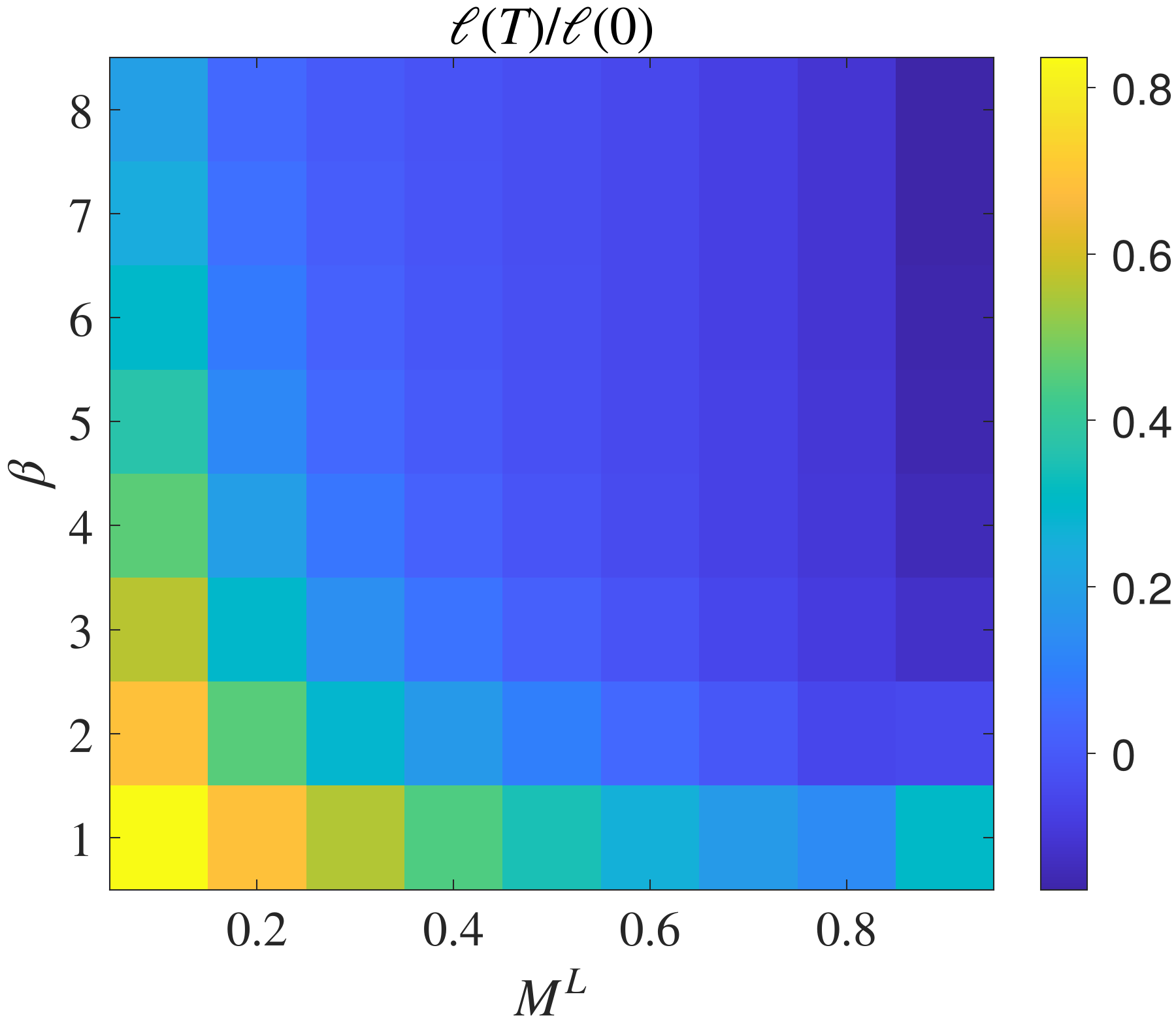}
        \caption{}
        \label{fig:cost_lf_varying_ml_beta}
    \end{subfigure}
    \begin{subfigure}[t]{0.49\linewidth}
        \centering
        \includegraphics[width=\linewidth]{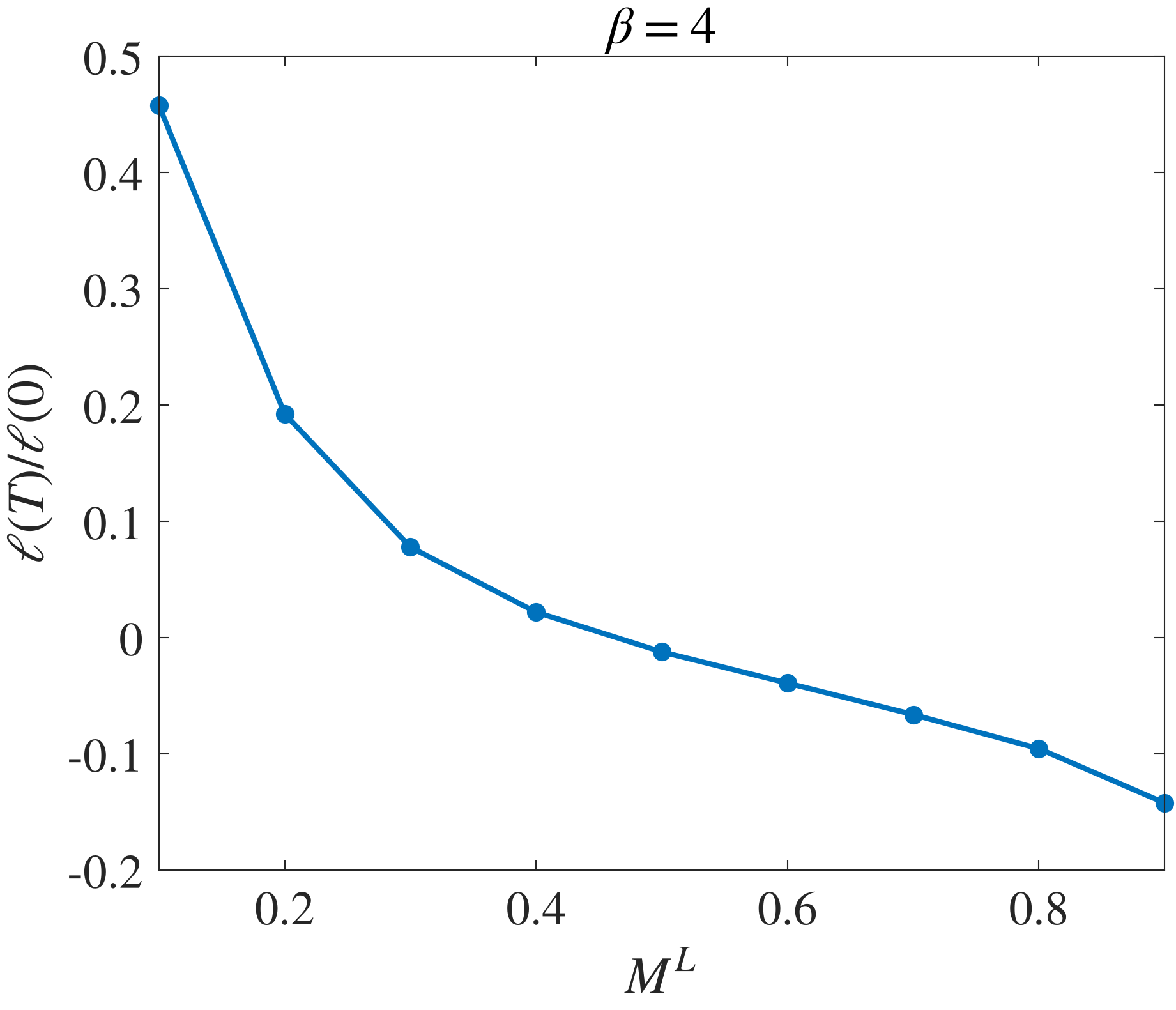}
        \caption{}
        \label{fig:cost_lf_varying_ml}
    \end{subfigure}
    \caption{Shepherding macroscopic validation -- aggregated results. (a) Normalized residual cost as
    a function of $\beta$ and $M^L$. (b) Normalized residual cost as a
    function of the leaders' mass $M^L$ for $\beta=4$.}
    \label{fig:shepherding_macro2}
\end{figure}

\begin{proof}
    We use the Lyapunov functional $U(t) = \frac{1}{2}\|e\|_2^2$ and, differentiating it in time, we obtain
    \begin{multline}
        (U(t))_t =\int_{\Omega} e(x, t)e_t(x, t)\,\mathrm{d}x
        \\=\int_{\Omega} \GC{e(x, t)}\nabla\cdot\left[D\nabla e(x, t)-e(x, t)\bar{v}(x)\right]\,\mathrm{d}x,
        \label{eq:Vt}
    \end{multline}
    where we use~\eqref{eq:err_dyn}. Applying integration by parts yields
    \begin{multline}
        (U(t))_t = - \int_{\Omega} \nabla e(x, t)\cdot\left[D\nabla e(x, t)-e(x, t)\bar{v}(x)\right]\,\mathrm{d}x,
    \end{multline}
    where boundary conditions allow for the boundary term to vanish.
    
    We note
    \begin{align}
         - D \int_{\Omega} [\nabla e(x, t)]^2 \,\mathrm{d}x 
        = -D\Vert (\nabla e(\cdot, t))\Vert_2^2.
        \label{eq:bound1}
    \end{align}
   Moreover,
   \begin{multline}\label{eq:ineq0}
        \left\vert \int_{\Omega} e(x, t)\nabla e(x, t) \cdot \bar{v}(x) \,\mathrm{d}x\right\vert \\\leq \Vert \bar{v}(x)\Vert_\infty\int_{\Omega} \vert e(x, t)\vert \vert \nabla e(x, t) \vert \,\mathrm{d}x\\
        \leq \Vert \bar{v}(x)\Vert_\infty \Vert e(x,t) \Vert_2\Vert \nabla e(x,t) \Vert_2,
    \end{multline}
    where we applied the Cauchy-Schwarz inequality in $\mathcal{L}^2(\Omega)$. Applying the Young inequality in the form $ab\leq \delta a^2 +\frac{1}{4\delta}b^2$ with $a = \Vert \nabla e \Vert_2$, $b =\Vert \bar{v}\Vert_\infty \Vert e\Vert_2$ and $\delta > 0$, yields
    \begin{multline}\label{eq:ineq1}
        \Vert \bar{v}(x)\Vert_\infty \Vert e(x,t) \Vert_2\Vert \nabla e(x,t) \Vert_2 \\\leq \delta\Vert \nabla e(x,t) \Vert_2^2 + \frac{\Vert \bar{v}(x)\Vert_\infty^2}{2\delta} U(t)
    \end{multline}
    Combining \eqref{eq:ineq0}, \eqref{eq:ineq1}, and \eqref{eq:bound1} yields
    \begin{align}
        U_t(t)\leq (- D + \delta)\,\Vert \nabla e(\cdot, t)\Vert_2^2 +  \frac{\Vert \bar{v}(x)\Vert_\infty^2}{2\delta} U(t)
    \end{align}
    Choosing $\delta=D/2$ and applying the Poincaré-Wirtinger inequality yields
    \begin{align}
        U_t(t)\leq - \left(DK_{PW} - \frac{\Vert \bar{v}(x)\Vert_\infty^2}{D}\right) U(t),
    \end{align}
    where $K_{PW}$ is the Poincaré constant of the domain. Under the proposition's hypotheses, the comparison lemma concludes the proof.
\end{proof}
\begin{remark}
    Propositions \ref{th:ss_existence} and \ref{th:stability_time_invariant} apply to both \eqref{eq:lead_macro} and \eqref{eq:foll_macro} when subject to a time-invariant drift. For the follower dynamics, non-negativity and mass conservation of the leader density imply $\Vert g*\bar\rho^L\Vert_\infty\leq\Vert g\Vert_\infty M^L$. Hence, whenever
    \begin{align}
        D^F K_{PW}-\frac{(\Vert g\Vert_\infty M^L)^2}{D^F}>0,
    \end{align}
    Proposition~\ref{th:stability_time_invariant} guarantees Assumption~\ref{ass:ges_steady_states} with $K$ equal to this quantity, uniformly over all admissible leader densities.
\end{remark}

Under Propositions \ref{th:ss_existence} and \ref{th:stability_time_invariant}, together with the steady-state expression \eqref{eq:ss_density}, we can tackle a shepherding problem using our mean-field feedback optimization approach. The control goal can be recast by considering the following cost to be optimized through the leaders' motion
\begin{align}\label{eq:agg_cost_lf}
    \int_\Omega\ell(\rho^F(x, t)) \,\mathrm{d}x,
\end{align}
with 
\begin{align}
    \ell(\rho^F(x, t)) := \mathrm{Var}(\rho^F(x, t)) - \lambda \,\mathrm{Ent}(\rho^F(x, t)),
\end{align}
where $\mathrm{Var}(\cdot)$ and $\mathrm{Ent}(\cdot)$ are the variance and entropy and $\lambda>0$ is a tuning parameter. For simplicity, we consider the case of aggregating followers about their average position, but the cost can be modified to account for a specific goal region in the variance term.  
Note that, for the specific problem we considered, the framework's assumptions about the steady-state and the cost apply only locally. 
}
\subsection{Numerical validation}
We validate the proposed leader--follower strategy at two different scales. First, we integrate the macroscopic dynamics \eqref{eq:macro_lf}. We then test the same feedback law on the corresponding stochastic agent-based model. In both cases the state space is the unit circle $ \Omega = \mathcal{S}=[-\pi,\pi]$ and  $\lambda=0.2$.

\subsubsection{Macroscopic setting}
\begin{figure*}[t]
    \centering
    \begin{subfigure}[t]{0.3\linewidth}
        \centering
        \includegraphics[width=\linewidth]{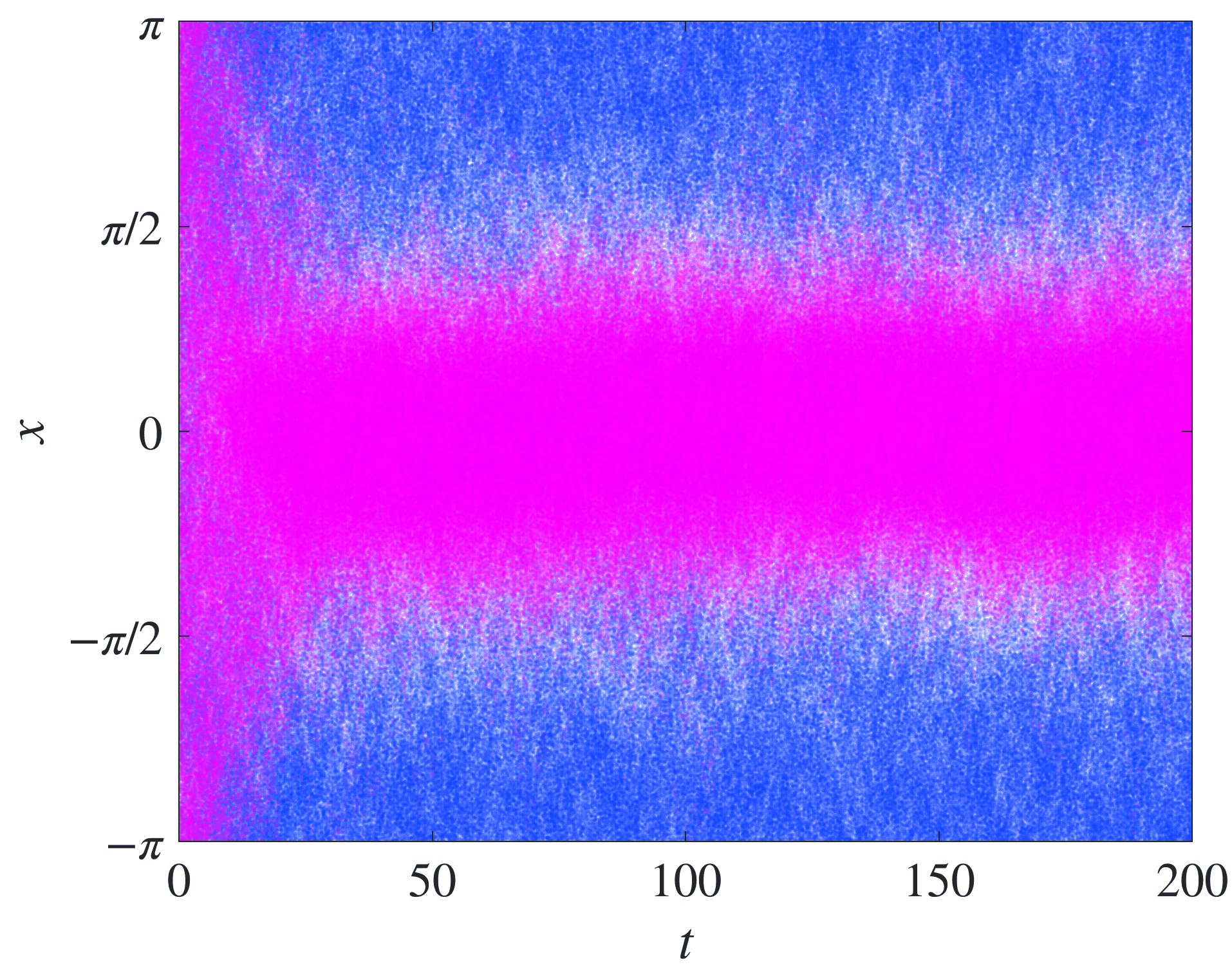}
        \caption{}
        \label{fig:agents_lf_micro}
    \end{subfigure}
    \hfill
    \begin{subfigure}[t]{0.3\linewidth}
        \centering
        \includegraphics[width=\linewidth]{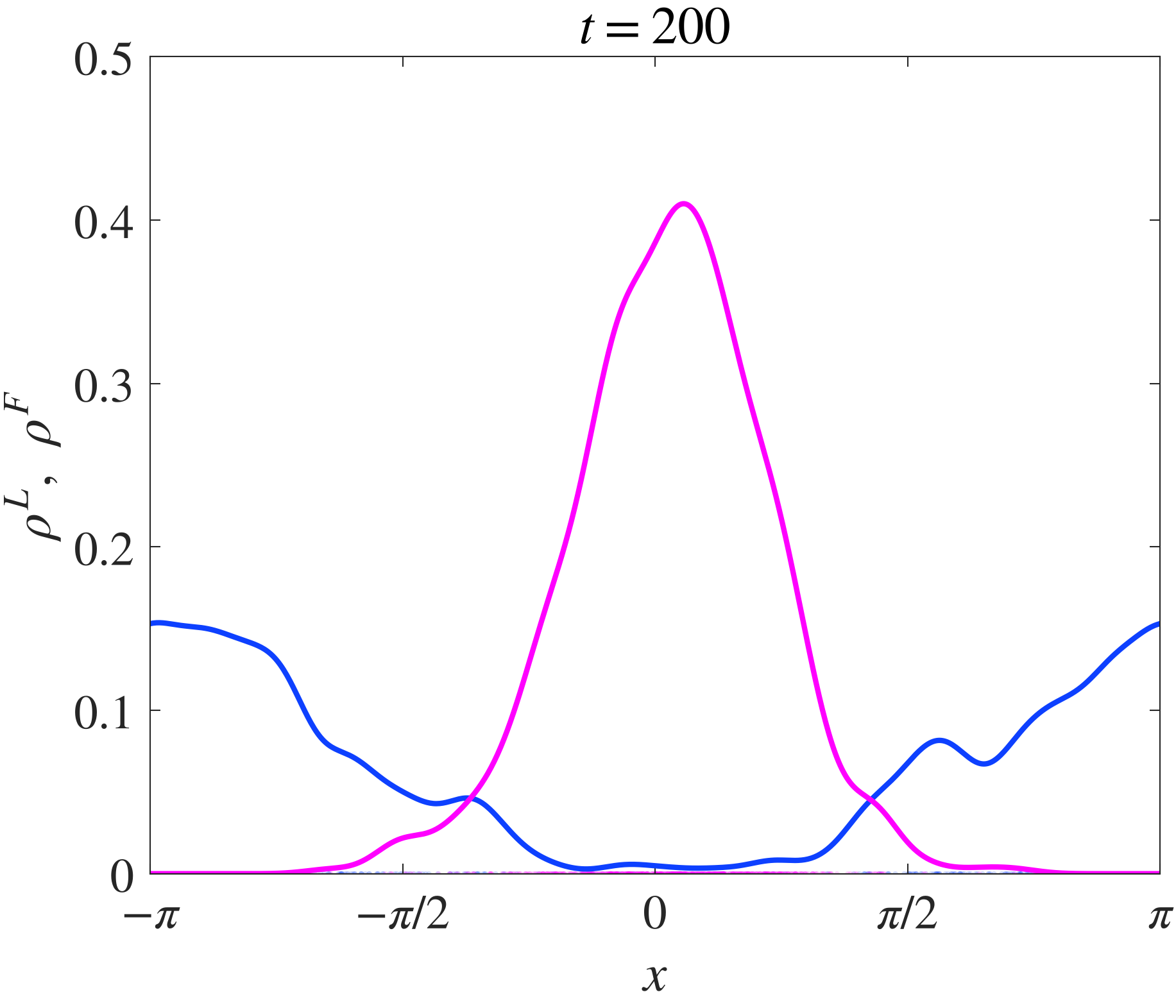}
        \caption{}
        \label{fig:disp_lf_micro}
    \end{subfigure}
    \hfill
    \begin{subfigure}[t]{0.3\linewidth}
        \centering
        \includegraphics[width=\linewidth]{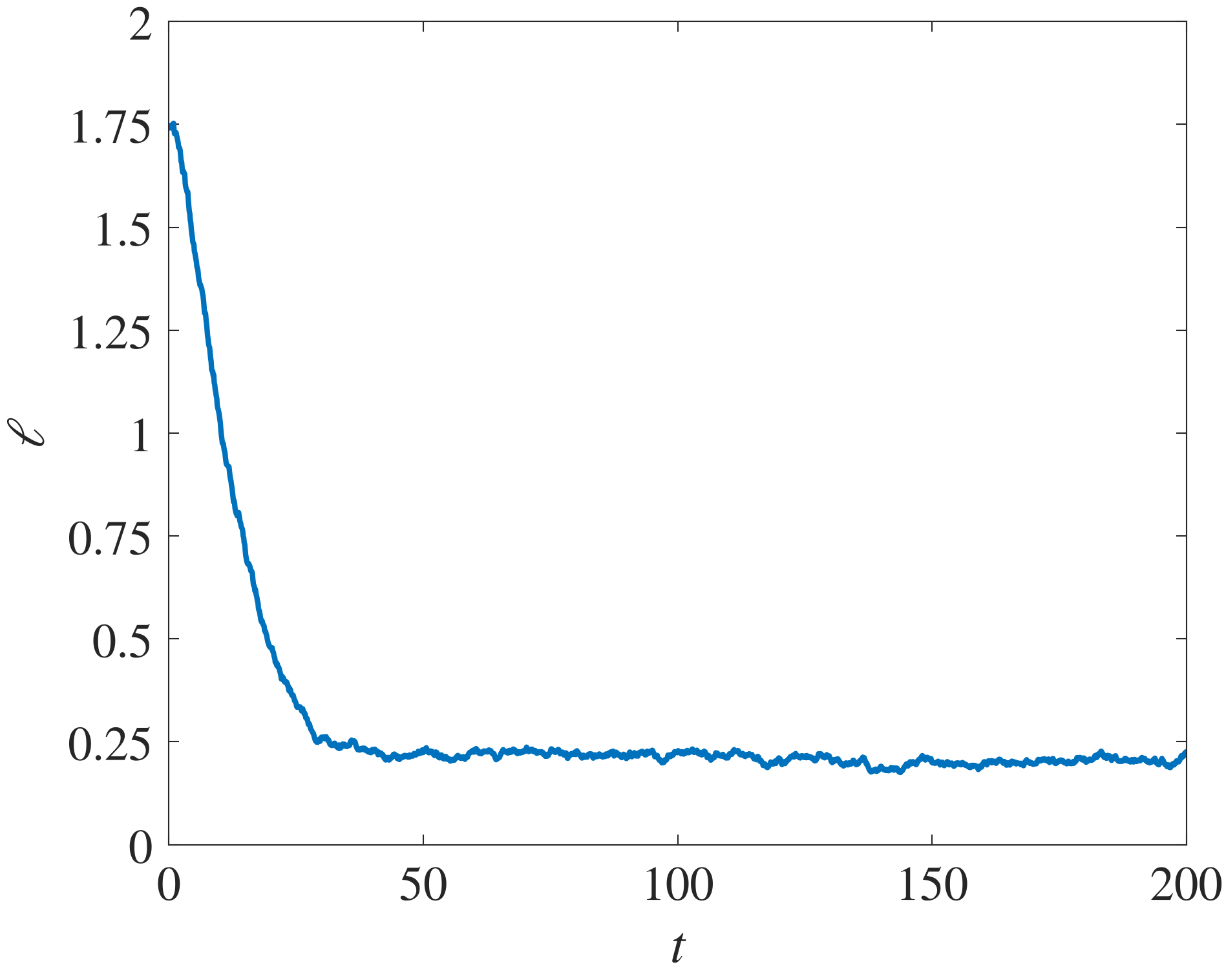}
        \caption{}
        \label{fig:cost_lf_micro}
    \end{subfigure}

    \caption{Shepherding agent-based validation. (a) Evolution of the agents
    in time and space, with leaders in blue and followers in magenta. (b)
    Kernel density estimates and agent positions at the final time. (c) Time
    evolution of the observed cost.}
    \label{fig:shepherding_micro}
\end{figure*}
We set $M^L=0.4$ and $M^F=0.6$ and initialize both populations with spatially uniform densities. We use $D^L=D^F=0.05$ and the repulsive leader--follower interaction kernel in \eqref{eq:int_kern}, with $L=\pi/4$ and $\beta=4$. The feedback gain is $\gamma=0.0005$. The spatial domain is discretized by a periodic grid with $\Delta x=0.01$. We integrate the system up to $T=200$ with time step $\Delta t=10^{-3}$.
The two Fokker--Planck equations are advanced with the Chang--Cooper scheme \cite{chang1970practical}. 

The periodic convolutions, spatial derivatives, inverse derivatives, and the adjoint entering the feedback law are evaluated spectrally by means of the discrete Fourier transform. In particular, after computing the prescribed density variation $\Phi=\rho^L_t$, the one-dimensional periodic Poisson problem is solved in the Fourier domain. This yields the zero-mean flux $J$ satisfying $J_x=\Phi$. The velocity applied to the leaders is then reconstructed according to \eqref{eq:u_finale}. In the numerical reconstruction, the denominator is bounded from below by a small positive tolerance. Moreover, to avoid excessively large velocities in regions where the leader density is very small, we impose $\lVert u\rVert_{L^\infty}\leq u_{\max}$, with $u_{\max}=0.5$. If the raw control exceeds this bound, the entire field is rescaled as $ \frac{u_{\max}}{\lVert u\rVert_{L^\infty}}u$.

Results are reported in Fig.~\ref{fig:shepherding_macro}. Figure \ref{fig:displacement_lf_macro} shows the leader and follower densities at $T=200$, while Fig.~\ref{fig:u_lf_macro} displays the bounded control field $u(x,t)$. Figure~\ref{fig:cost_lf_macro} reports the observed cost $\ell(\rho^F(t))$ defined in \eqref{eq:agg_cost_lf}. For the nominal parameters, the cost decreases overall from $\approx 1.7$ to $\approx0.03$. 

To assess the role of the leaders' mass and of the interaction strength, we repeat the same experiment for $M^L\in\{0.1,0.2,\ldots,0.9\}$, setting $M^F=1-M^L$, and for $\beta\in\{1,2,\ldots,8\}$. For each pair $(M^L,\beta)$, the system is initialized with uniform densities and integrated
up to $T=200$. We record the normalized residual cost
\begin{align}
    \frac{\ell(\rho^F(\cdot,T))} {\ell(\rho^F(\cdot,0))}.
\end{align}
The results in Fig.~\ref{fig:cost_lf_varying_ml_beta} show that $\bar{\ell}$ decreases as either $M^L$ or $\beta$ increases over the sampled parameter range. Figure~\ref{fig:cost_lf_varying_ml} highlights the same trend with respect to $M^L$ for $\beta=4$. The limiting cases $M^L=0$, in which no leaders are present, and $M^L=1$, in which no followers are present, are not included in the sweep. Note that the negative values of the residual cost are due to the entropic term.

\subsubsection{Agent-based validation}
We finally apply the same feedback construction to the stochastic agent-based dynamics in \eqref{eq:agent_based_lf}. We consider $400$ leaders and $600$ followers, whose initial positions are sampled uniformly on the torus. Each leader and follower carries mass $M^L/400$ and $M^F/600$, respectively. The remaining physical and numerical parameters, including $D^L$, $D^F$, $L$, $\beta$, $\gamma$, $u_{\max}$, $\Delta t$, and $T$, are the same as in the macroscopic experiment.

At every time step, the empirical distributions are converted into smooth periodic densities through a circular Gaussian kernel density estimator. The bandwidth used here is $60\Delta x$. These densities are supplied to the macroscopic feedback operator, including the same global control rescaling used in the PDE experiment. The resulting control field is then linearly interpolated at the leaders' positions according to the macro--micro bridge \eqref{eq:macro-micro-bridge}. The stochastic particle dynamics are integrated with the Euler--Maruyama method, with periodic wrapping of all positions. 

Figure~\ref{fig:agents_lf_micro} shows the resulting agent trajectories, and Fig.~\ref{fig:disp_lf_micro} reports the final kernel density estimates together with the final particle positions. The observed cost is shown in Fig.~\ref{fig:cost_lf_micro}; for the displayed realization it decreases overall from $\approx1.7$ to $\approx 0.2$. Despite finite-population fluctuations and density-estimation effects, the microscopic experiment reproduces the same qualitative concentration mechanism observed in the macroscopic simulation.

\section{Conclusions}\label{sec:conclusions}

This work developed a framework for coordinating large populations of stochastic agents in leader–follower configurations through mean-field feedback optimization. By applying continuification, we recast the control task in density space and coupled it with an optimization problem representing the desired collective behavior. An approximate gradient flow, driven by measurements of the followers’ density, linked the optimization process to the evolving system, allowing control and optimization to proceed concurrently. A timescale separation analysis \GC{established that the closed loop achieves asymptotic stationarity of the reduced objective and asymptotic tracking of the follower steady-state map.}

\bibliographystyle{ieeetr}
\bibliography{references}

\end{document}